\documentclass[aps,preprint,nopacs,superscriptaddress,12pt]{revtex4-2}
\usepackage{amsmath, amsxtra, verbatim}
\usepackage{setspace}
\usepackage{float}
\usepackage[utf8]{inputenc}
\usepackage{xspace}
\usepackage{physics}
\usepackage{graphicx}
\usepackage[dvipsnames]{xcolor}
\usepackage[separate-uncertainty=true,multi-part-units=single]{siunitx}
\usepackage[version=4]{mhchem}
\usepackage{xr-hyper}
\usepackage{gensymb}
\usepackage[multiple]{footmisc}
\usepackage[colorlinks, citecolor={blue}, linkcolor={black}, urlcolor={blue}]{hyperref}
\usepackage{titlesec}
\usepackage[normalem]{ulem}
\usepackage{caption}
\usepackage{float}
\usepackage{ragged2e}
\titleformat{\section}{\normalfont\Large\bfseries}{\thesection}{1ex}{}
\titleformat{\subsection}{\normalfont\large\bfseries}{\thesubsection}{1ex}{}

\usepackage{booktabs}
\usepackage{lineno}

\newcommand{\placeholder}[1]{}

\renewcommand{\thesection}{\arabic{section}}
\renewcommand{\thesubsection}{\arabic{section}.\arabic{subsection}}

\makeatletter
\def\@caption@fignum@sep{: }
\makeatother

\makeatletter
\def\makeLineNumber{\linenumberfont\llap{\hb@xt@\linenumberwidth{\hskip\linenumbersep\LineNumber\hss}\hskip 20pt}}
\makeatother

\makeatletter
\newcommand*{\newbibstartnumber}[1]{%
  \apptocmd{\thebibliography}{%
    \global\c@NAT@ctr #1\relax
    \addtocounter{NAT@ctr}{-1}%
  }{}{}%
}

\def\bibsection{\expandafter\section\expandafter*\expandafter{~\refname}\@nobreaktrue}
\makeatother

\begin{document}
\setstretch{1}
\setlength{\parskip}{0pt}
\raggedbottom

\title{Topological flat bands, fractional quantum anomalous Hall effects, and superconductivity in moir\'{e} semiconductors}

\author{Ning Mao}
\affiliation{Max Planck Institute for Chemical Physics of Solids, 01187, Dresden, Germany}

\author{Ang-Kun Wu}
\affiliation{Department of Physics and Astronomy, University of Tennessee, Knoxville, TN, USA}

\author{Cheng Xu}
\affiliation{Max Planck Institute for Chemical Physics of Solids, 01187, Dresden, Germany}

\author{Fan Xu}
\affiliation{Key Laboratory of Artificial Structures and Quantum Control (Ministry of Education), School of Physics and Astronomy, Shanghai Jiao Tong University, Shanghai 200240, China}

\author{Xiaoxue Liu}
\email{xxliu90@sjtu.edu.cn}
\affiliation{Key Laboratory of Artificial Structures and Quantum Control (Ministry of Education), School of Physics and Astronomy, Shanghai Jiao Tong University, Shanghai 200240, China}
\affiliation{State Key Laboratory of Micro-nano Engineering Science, Tsung-Dao Lee Institute, Shanghai Jiao Tong University, Shanghai 200240, China}

\author{Yang Zhang}
\email{yangzhang@utk.edu}
\affiliation{Department of Physics and Astronomy, University of Tennessee, Knoxville, TN, USA}
\affiliation{Min H. Kao Department of Electrical Engineering and Computer Science, University of Tennessee, Knoxville, Tennessee, USA}

\author{Tingxin Li}
\email{txli89@sjtu.edu.cn}
\affiliation{Key Laboratory of Artificial Structures and Quantum Control (Ministry of Education), School of Physics and Astronomy, Shanghai Jiao Tong University, Shanghai 200240, China}
\affiliation{State Key Laboratory of Micro-nano Engineering Science, Tsung-Dao Lee Institute, Shanghai Jiao Tong University, Shanghai 200240, China}

\maketitle

\section*{Abstract}
The fractional quantum anomalous Hall (FQAH) effect is a lattice analog of the fractional quantum Hall (FQH) effect, distinguished by its emergence at zero magnetic field. This quantum state hosts fractionally charged anyonic excitations and provides a route toward fault-tolerant topological quantum computation. Although first theorized more than a decade ago, the FQAH effect was only recently realized experimentally, an advance that has driven a sustained wave of activity in correlated topological matter. The discovery was made in moir\'{e} superlattices formed from twisted two-dimensional (2D) semiconductors, where band topology and effective Coulomb interactions can be independently tuned by twist angle, displacement field, and dielectric screening. This review summarizes the key theoretical and experimental advances of the past five years, beginning with the prediction of topological flat bands in semiconductor moir\'{e} systems, followed by a review of the recent experimental progress on the FQAH effect and unconventional superconductivity based on semiconductor moir\'{e} materials. We conclude with an outlook on possible non-Abelian states and hybrid FQAH--superconductor platforms for topological quantum computation.

\section{Introduction}
A long-standing goal in condensed-matter physics is to realize, on a lattice and at zero magnetic field, strongly correlated topological phases. Such phases were first encountered in the fractional quantum Hall (FQH) effect~\cite{stormer1999fractional}. There, a partially filled Landau level hosts fractionally charged anyonic excitations and exhibits a topologically protected ground-state degeneracy. 
The lattice realization poses a sharp materials challenge. Most proposals start from an isolated band that is simultaneously narrow, topologically nontrivial, quantum-geometrically favorable, and interaction-dominated. When these conditions are met, Coulomb interactions can stabilize fractional Chern insulators (FCIs)~\cite{sheng2011fractional,tang2011high,sun2011nearly,neupert2011fractional,regnault2011fractional}.
At zero magnetic field, such a state carries a fractionally quantized Hall conductance and is termed a fractional quantum anomalous Hall (FQAH) insulator.
The parent band need not be topological, since strong interactions can also generate Chern bands from trivial ones~\cite{kourtis2018symmetry,dong2024theory,dong2023anomalous,zhou2023fractional}, and FCIs can even emerge directly in bands with zero Chern number~\cite{simon2015fractional,lin2026fractional,liu2025topological,lu2025bosonic,zhou2026mixed}. Even so, most work toward FQAH states has focused on engineering flat Chern bands with suitable quantum geometry.

Moir\'{e} superlattices formed from twisted or lattice-mismatched two-dimensional materials offer a natural route to such bands. Their long-period supercells generate narrow minibands and large interaction-to-bandwidth ratios~\cite{bistritzer2011moire,li2010observation}, while twist angle, displacement field, and dielectric environment provide versatile means of tuning the electronic structure. The discovery of correlated insulators and superconductivity in magic-angle twisted bilayer graphene (TBG) first established the flat-band paradigm in this setting~\cite{cao2018correlated,cao2018unconventional}. In semiconductor moir\'{e} systems, early theory established that transition-metal dichalcogenide (TMD) moir\'{e} heterobilayers host narrow but topologically trivial minibands that realize Hubbard-model physics on a triangular lattice~\cite{wu2018hubbard}. Subsequent theoretical studies then pointed out that R-type twisted homobilayer TMDs could realize topological flat bands directly through spin--valley locking, layer-pseudospin texture, and lattice reconstruction~\cite{wu2019topological,yu2020giant,devakul2021magic}, without the magic-angle fine-tuning required in graphene.

These predictions have now been experimentally realized in TMD moir\'{e} platforms. Tunable topological flat bands and the integer quantum anomalous Hall (IQAH) effect were first demonstrated in MoTe$_2$/WSe$_2$ moir\'{e} heterobilayers~\cite{li2021quantum}. Subsequently, optical and transport studies on twisted bilayer MoTe$_2$ (tMoTe$_2$) revealed integer and fractional Chern insulators at zero magnetic field~\cite{cai2023signatures,zeng2023thermodynamic,park2023observation,xu2023observation}. In parallel with the tMoTe$_2$ discoveries, rhombohedral multilayer graphene aligned with hexagonal boron nitride (hBN) emerged as a second platform for the FQAH/FCI physics, first demonstrated in pentalayer~\cite{lu2024fractional} and subsequently extended to tetralayer and hexalayer systems~\cite{lu2025extended,xie2025tunable,choi2025superconductivity,li2025stacking}. More recently, a twisted graphene heterostructure consisting of Bernal bilayer graphene and rhombohedral tetralayer graphene (BLG/R4G) was shown to host a fractional Chern insulator within a high-Chern-number band~\cite{li2026fractional}, further expanding the landscape of fractional topological states. Superconductivity has appeared in the same family of twisted homobilayer TMD platforms~\cite{xia2025superconductivity,guo2025superconductivity,xu2025signatures,xia2026bandwidth,guo2026angle,sun2026twist}, revealing rich connections between superconductivity and strongly correlated electronic phases. In twisted bilayer WSe$_2$ (tWSe$_2$) and large-angle tMoTe$_2$, superconducting states emerge near a Mott insulator, accompanied by antiferromagnetic correlations, Fermi-surface reconstruction, and strange-metal behavior, exhibiting similarities to the phenomenology of cuprate superconductors. In small-angle tMoTe$_2$, superconductivity develops from a valley-polarized Chern-band normal state in close proximity to FQAH phases, sharpening the central question of whether pairing in flat Chern bands is tied to band quantum geometry and its correlated parent states. In parallel, large-scale first-principles modeling, machine-learning-assisted structural relaxation, and realistic many-body calculations now reproduce moir\'{e} band structures and correlated phases with increasing fidelity~\cite{zhang2024polarization,jia2024moire,mao2024transfer,bao2025transfer,mao2025universal,liu2025dpmoire,zhang2024universal,qi2026chern}, positioning moir\'{e} semiconductors as a single platform where topology, fractionalization, and pairing can be studied within one materials-realistic phase diagram.

In this review, we summarize recent progress on topological flat bands, FQAH effects, and superconductivity in moir\'{e} semiconductors, with emphasis on twisted TMD homobilayers. For an overview and in-depth discussion of the FQAH effect and other discoveries in TMD moir\'{e} and rhombohedral graphene systems, we refer the reader to several recent reviews~\cite{mak2022semiconductor,bernevig2025fractional,cao2025fractional,zhai2025twistronics,li2026quantum,li2026fractionalreview}. We discuss how moir\'{e} geometry, lattice relaxation, and large-scale modeling combine to produce topological flat bands; review the theoretical framework that connects flat Chern bands to strong interactions and FCI stability; survey the experimental discoveries of correlated, topological, fractional, and superconducting phases in moir\'{e} TMD systems; and outline open challenges and future directions including small-angle device fabrication, non-Abelian FQAH states, and the prospects for topological quantum computation.

\section{From moir\'{e} geometry to topological flat bands}

\subsection{Moir\'{e} geometry and the formation of superlattices}

Two-dimensional (2D) semiconductors are van der Waals materials with thicknesses of one or a few atomic layers~\cite{chhowalla2016two,lemme20222d}, of which the TMDs $\mathrm{MX_2}$ ($M = \mathrm{Mo}, \mathrm{W}$; $X = \mathrm{S}, \mathrm{Se}, \mathrm{Te}$) are central to the moir\'e flat bands~\cite{wang2012electronics,mak2016photonics,schaibley2016valleytronics}. Two TMD monolayers form a homobilayer if identical and a heterobilayer if dissimilar. Most heterobilayers exhibit a type-II band alignment, with the valence- and conduction-band edges residing on different layers~\cite{ozccelik2016band}. In homobilayers, the layers stack in two relative orientations: R-type (parallel, inversion symmetry broken) and H-type ($180^\circ$ rotated, inversion symmetric). In some literature, R-type stacking is also referred to as AA or $0^\circ$-aligned stacking, whereas H-type stacking is referred to as AB or $60^\circ$-aligned stacking. Throughout this review, we consistently use the terms R-type and H-type for these two orientations.
Stacking two such layers with a small twist or lattice mismatch superimposes their lattices into a moir\'e superlattice. For two layers with lattice constants $a_t$ and $a_b$, twist angle $\theta$, and lattice mismatch
$r = a_t/a_b$, the moir\'e period is
$L_m = a_t/\sqrt{1 - 2r\cos\theta + r^2} = a_t a_b/\sqrt{a_t^2 + a_b^2 - 2a_t a_b\cos\theta}$. In the matched small-angle limit
$r = 1$, this reduces to the well-known scaling law
$L_m \simeq a_b/\theta$. A commensurate moir\'e supercell exists when its lattice
vectors can be written as integer combinations of the primitive vectors of both
layers~\cite{lopes2007graphene,yu2017moire}, and the superlattice is incommensurate otherwise.

\begin{figure}[H]
\centering
\includegraphics[width=\textwidth]{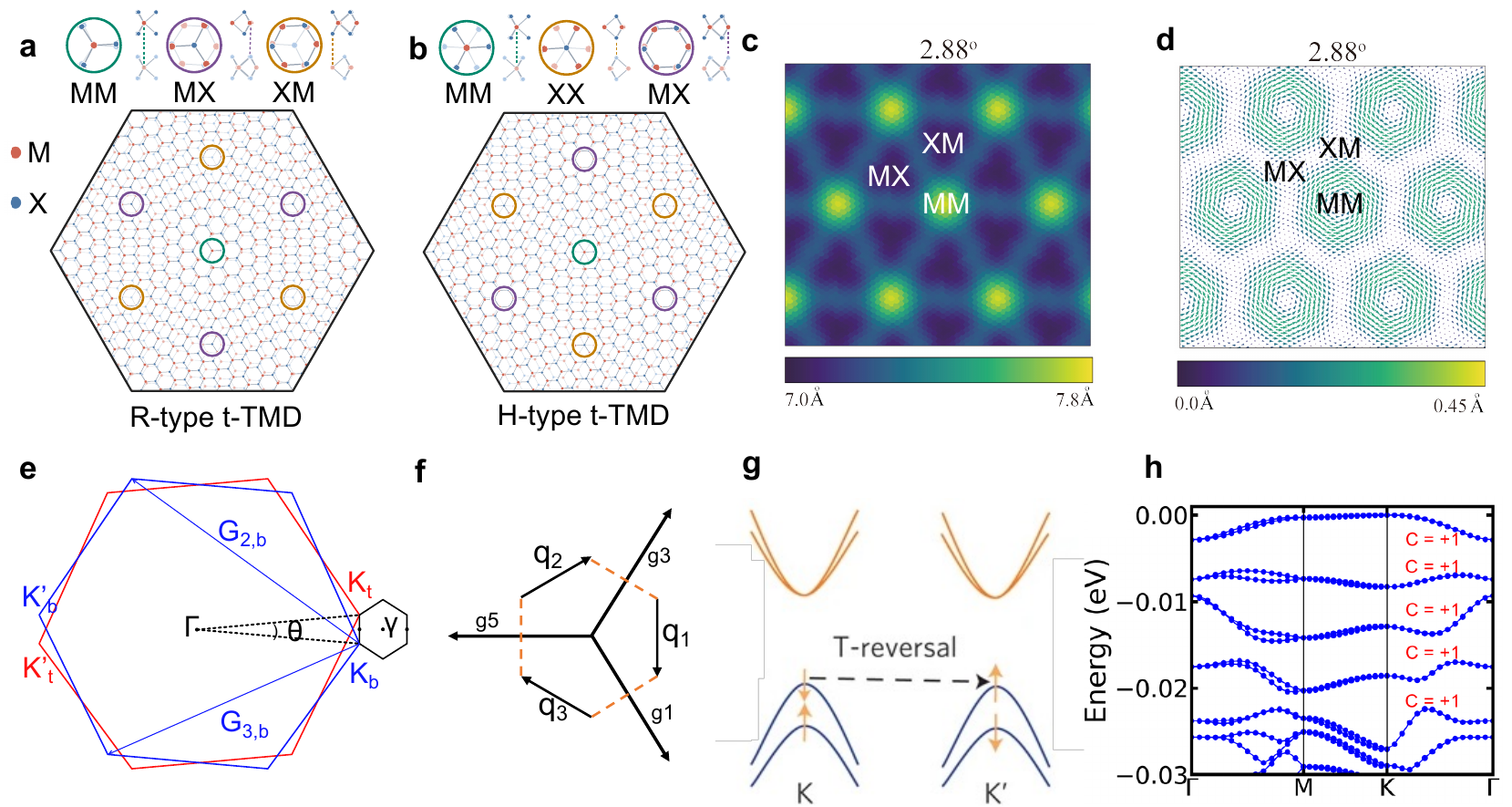}
\caption{\textbf{Moir\'e geometry, lattice relaxation, and flat Chern bands in twisted TMD homobilayers.}
(\textbf{a}) R-type twisted TMD homobilayer. The upper row shows the three high-symmetry local stacking configurations MM, MX, and XM, and the lower panel shows the corresponding R-type moir\'e superlattice.
(\textbf{b}) H-type twisted TMD homobilayer. The upper row shows the three high-symmetry local stacking configurations MM, XX, and MX, and the lower panel shows the corresponding H-type moir\'e superlattice. In both panels, M and X denote transition-metal and chalcogen atoms, respectively; MX indicates that a transition-metal atom in the top layer is aligned with a chalcogen atom in the bottom layer.
(\textbf{c}) Local interlayer distance of the relaxed $2.88^\circ$ twisted MoTe$_2$ bilayer, taken as the
vertical Mo--Mo separation between the two layers. The interlayer distance is largest in the MM regions and smallest in the MX/XM regions.
(\textbf{d}) In-plane displacement of the top-layer Mo atoms relative to the rigidly twisted
bilayer. Arrows show the direction of the displacement and color shows its magnitude. The
displacements rotate around the MM regions, which enlarges the energetically favorable
MX/XM domains.
(\textbf{e}) Relation between the Brillouin zone (BZ) of a monolayer and the moir\'e Brillouin zone (mBZ) of a twisted bilayer.
(\textbf{f}) Relation between the moir\'e coupling vectors $\mathbf{q}_{1,2,3}$ and the reciprocal lattice vectors $\mathbf{g}_{1,3,5}$ of the mBZ.
(\textbf{g}) Illustration of spin--valley locking in transition-metal dichalcogenides (TMDs), where the spin-down band at the K valley is related to the spin-up band at the K$'$ valley through time-reversal symmetry.
(\textbf{h}) Calculated band structure of the single-$K$-valley sector of twisted bilayer MoTe$_2$ at a twist angle of 1.89$^\circ$, showing five flat bands near the Fermi level, each with $C=+1$. The time-reversal-partner bands in the $K'$ valley carry $C=-1$.
Panels (\textbf{c}) and (\textbf{d}) are adapted from Figs.~1b and 1d of Ref.~\cite{mao2024transfer}. Panel (\textbf{e}) is redrawn following Fig.~2a of Ref.~\cite{wu2019topological}. Panel (\textbf{g}) is adapted from Fig.~1b of Ref.~\cite{mak2012control}. Panel (\textbf{h}) is adapted from Fig.~1a of Ref.~\cite{xu2025multiple}.
}
\label{Fig1}
\end{figure}

Within the moir\'e supercell, both homo- and heterobilayers exhibit three high-symmetry local stacking registries, related by in-plane sliding~\cite{zhang2017interlayer,liu2014evolution,van2014tailoring}.
In TMD homobilayers, the relevant high-symmetry stackings are MM, MX, and XM for R-type stacking, and MM, MX, and XX for H-type stacking (Fig.~\ref{Fig1}a--b). Here, M and X denote the transition-metal and chalcogen atoms, respectively; for example, MX indicates that a transition-metal atom in the top layer is aligned with a chalcogen atom in the bottom layer. In each system the low-energy registries bind more tightly than the high-energy ones. In R-type TMD bilayers the equivalent MX and XM registries are favored over MM, whereas in H-type bilayers the MX registry is favored over the MM and XX registries.
Lattice relaxation expands the low-energy domains while compressing the high-energy cores, and this reconstruction becomes increasingly pronounced as the twist angle decreases~\cite{zhai2025twistronics}.

This spatially modulated stacking, together with the strain it induces, enters the low-energy theory as two slowly varying terms: an
intralayer moir\'e potential $V_l(\mathbf{r})$ within each layer $l$ and an
interlayer tunneling $T(\mathbf{r})$ coupling the two layers. 
Retaining the lowest
harmonics, these read
$V_l(\mathbf{r}) = 2V_m \sum_{j=1,3,5} \cos(\mathbf{g}_j \cdot \mathbf{r} \pm \psi)$
and
$T(\mathbf{r}) = \omega \sum_{j=1}^{3} e^{i\mathbf{q}_j \cdot \mathbf{r}}$
~\cite{wu2019topological}, where $V_m$ and $\omega$ set the strengths of 
moir\'e potential and tunneling, $\psi$ is a phase fixed by the stacking geometry, and the $\mathbf{g}_j$ are
moir\'e reciprocal lattice vectors (Fig.~\ref{Fig1}e--f). Both expressions are written for the $K$ valley of an R-type homobilayer, with $T(\mathbf{r})$ describing spin-conserving tunneling between the $K$ valleys of the two layers; the $K'$ valley follows by time reversal. The two sets of vectors enter differently: the $\mathbf{g}_j$ are moir\'e reciprocal lattice vectors and generate an intralayer modulation within each layer, whereas the $\mathbf{q}_j$ connect the $K$ points of the top and bottom layers and carry the interlayer momentum transfer, with $|\mathbf{q}_j| = |\mathbf{g}_j|/\sqrt{3}$ (Fig.~\ref{Fig1}f). Large-scale first-principles calculations of commensurate moir\'e supercells have been widely used to determine the continuum-model parameters by fitting the corresponding band structures. The resulting interlayer tunneling and intralayer potential parameters are typically on the order of $10\,\mathrm{meV}$. Despite their simple leading-harmonic forms, these continuum models can accurately reproduce both the dispersions and the topological properties of the three highest valence bands obtained from density functional theory (DFT) calculations over the twist-angle range of approximately $3^\circ$--$5^\circ$~\cite{zhang2024polarization,jia2024moire,mao2024transfer}. Their quantitative applicability outside this range, however, requires further assessment, particularly at very small angles, where lattice relaxation and higher-order Fourier harmonics may become important, and at large angles, where the long-wavelength continuum approximation becomes less reliable. The intralayer potential
$V_l(\mathbf{r})$ modulates the band edge across the moir\'e cell and confines
carriers within specific stacking domains, affecting the moir\'e bandwidth, while the
interlayer tunneling $T(\mathbf{r})$ hybridizes the two layers and opens gaps between
the resulting minibands.

Whether the resulting bands are topologically nontrivial also depends, in part, on the orbital character of the underlying valley. In most twisted heterobilayers, a substantial type-II band offset, often several hundred meV, suppresses interlayer hybridization and band inversion~\cite{wu2019topological,zhang2021spin}. In twisted homobilayers, the $\Gamma$-valley valence bands are dominated by out-of-plane $d_{z^2}$ orbitals with large interlayer overlap, whereas the $K$-valley valence bands are composed of in-plane $d_{x^2-y^2},d_{xy}$ orbitals with weaker coupling and valley-dependent complex tunneling phases~\cite{liu2013three,angeli2021gamma}. Homobilayers from WS$_2$, MoS$_2$, or MoSe$_2$ remain trivial because their valence band maximum (VBM) lies at $\Gamma$, while homobilayers such as MoTe$_2$ or WSe$_2$ with $K$-valley VBM are predicted to host topologically nontrivial flat valence bands. 
A recently identified class of M-point moir\'e materials further extends this design space, where a quasi-one-dimensional dispersion enhances flat-band localization~\cite{cualuguaru2025moire,lei2025moire}.

\subsection{Early theory of flat bands, topological insulators, and quantum anomalous Hall states}

The concept of a flat band---an electronic band with extremely weak dispersion---has a long theoretical history. Early studies in the 1980s revealed that certain geometrically frustrated lattices, such as the Lieb, kagome, and dice lattices, can support strictly localized electronic states arising from lattice geometry among different hopping paths~\cite{sutherland1986localization}. These early examples demonstrated that flat bands can arise purely from lattice geometry rather than electron correlation. In the following decades, theoretical efforts extended this idea to include topological flat bands, in which a nearly dispersionless band also carries a nontrivial Chern number. Subsequent theoretical studies demonstrated that appropriately engineered tight-binding models can host flat Chern bands, potentially realizing fractional quantum Hall states without magnetic fields~\cite{sheng2011fractional,tang2011high,sun2011nearly,neupert2011fractional,regnault2011fractional}.

A major breakthrough came in 2018~\cite{bistritzer2011moire,cao2018correlated,cao2018unconventional}, when the discovery of correlated insulating and superconducting states in magic-angle TBG established an experimentally tunable platform for flat-band physics. Motivated by these discoveries, researchers turned to twisted TMD bilayers as an alternative moir\'e platform.
It was soon realized that the long-range periodic moir\'e potential in twisted TMD bilayers can also give rise to a narrow valence band near the Fermi level~\cite{wu2018hubbard}.
Distinct from the highly degenerate flat bands in TBG, the flat bands in twisted TMD bilayers are only twofold degenerate, which simplifies both numerical analysis and the construction of effective low-energy models.
Continuum and Hubbard-model treatments predict that topological insulators emerge in twisted TMD homobilayers~\cite{wu2019topological,yu2020giant}. At small twist angles, the valence bands near the K valley can be described by a bilayer pseudospin model, which forms a skyrmion-like pattern in real space. The topmost moir\'e valence bands in K and K' valleys form a pair of topological bands with opposite Chern numbers, realizing a two-dimensional topological insulator with time-reversal symmetry, which is closely analogous to the quantum spin Hall (QSH) effect originally predicted in the Kane--Mele model~\cite{kane2005quantum,kane2005z}. Subsequent work has established that marginally twisted TMD bilayers and TBG undergo substantial atomic reconstruction, forming commensurate stacking domains separated by dislocation networks~\cite{naik2019kolmogorov,weston2020atomic,rosenberger2020twist,carr2018relaxation,enaldiev2020stacking,ezzi2024analytical,xie2023lattice}. This reconstruction in turn narrows the moir\'e bands~\cite{naik2018ultraflatbands} and alters their topological character, as reflected in the $C_{3z}$ symmetry eigenvalues that determine the Chern number~\cite{devakul2021magic,wang2024fractional}, motivating the machine-learning treatments described in the next subsection.

\subsection{Machine learning and realistic moir\'{e} materials modeling}

As the twist angle decreases, the number of atoms in the moir\'e superlattice increases rapidly. For instance, when the twist angle is $0.88^\circ$, the moir\'e supercell of a twisted TMD bilayer contains 25,314 atoms. Performing direct DFT-based lattice relaxation on such large systems is therefore prohibitively expensive. Recently, several studies have introduced machine-learning force-field approaches to construct accurate neural network models for structural relaxation~\cite{zhang2024polarization,jia2024moire,mao2024transfer,liu2025dpmoire}, building on a broader machine-learning landscape that includes equivariant graph neural-network potentials~\cite{batatia2022mace}, universal pretrained models~\cite{yang2024mattersim}, and methods that directly learn the Kohn--Sham Hamiltonian~\cite{gong2023general}.

\begin{figure}[H]
\centering
\includegraphics[width=5in]{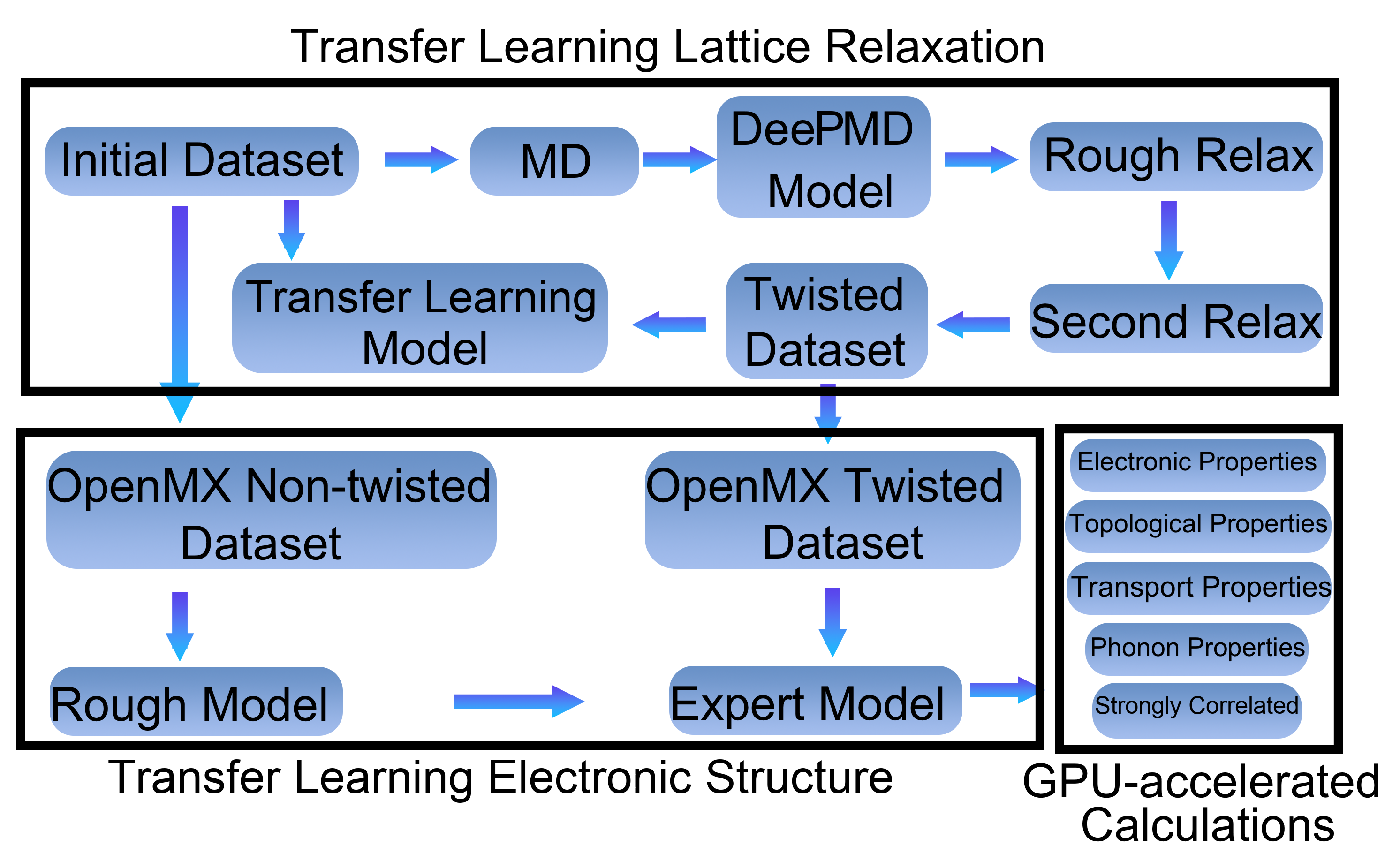}
\caption{
\textbf{Transfer-learning workflow for modeling moir\'e materials.}
The framework comprises three stages. (i) Transfer-learning lattice relaxation: an initial DeePMD neural-network potential is trained on perturbed non-twisted stacking configurations using molecular-dynamics (MD) energies and forces, used to coarsely relax large-angle moir\'e structures, and then fine-tuned on a twisted dataset refined by \emph{ab initio} (VASP) relaxation. (ii) Transfer-learning electronic structure: OpenMX calculations on the non-twisted dataset train a rough model that predicts Hamiltonian and overlap matrices, which is fine-tuned on the twisted dataset into an expert model valid for arbitrary configurations. (iii) GPU-accelerated calculations: the relaxed structures are fed to the expert model to infer Hamiltonian and overlap matrices, from which electronic, topological, transport, phonon, and strongly correlated properties are computed. The workflow is adapted and extended from Fig.~5 of Ref.~\cite{mao2024transfer}.
}
\label{Fig2}
\end{figure}

A common strategy (Fig.~\ref{Fig2}) is transfer learning: a DeePMD~\cite{zhang2018deep} potential trained on non-twisted reference structures provides initial relaxed geometries for large twisted supercells, and a small twisted dataset then fine-tunes the model. The same idea extends to electronic structure: a transfer-learning framework that directly predicts moir\'e Hamiltonians for unit cells and nanoribbons~\cite{bao2025transfer} enables full band-structure calculations on supercells with $\sim 10^7$ orbitals. Within these theoretical frameworks, a topological phase diagram of tMoTe$_2$ extending to twist angles below $1^\circ$ was constructed, and five $C=1$ valence bands were identified at $\theta=1.89^\circ$~\cite{xu2025multiple,mao2025universal}. GPU-accelerated transport simulations built on the same framework further reveal a strong enhancement of spin Hall conductivity with decreasing twist angle, originating from isolated Chern bands and Fermi-surface reconstruction~\cite{mao2025universal}. Overall, these advances reduce lattice relaxation from $O(N^3)$ to $O(N)$ and bring electronic-structure calculation and transport evaluation onto a common computational footing for realistic large-scale moir\'e systems.

\subsection{Chern-band topology: consensus and open questions}

For the topmost moir\'e valence band of tMoTe$_2$, early continuum-model studies established that each spin--valley sector carries a nonzero valley Chern number $|C_1|=1$, with time-reversal-related valleys carrying opposite signs~\cite{wu2019topological,yu2020giant,devakul2021magic}. This prediction was subsequently confirmed experimentally through the St\v{r}eda evolution of the $\nu=-1$ incompressible state and quantized anomalous Hall transport~\cite{cai2023signatures,zeng2023thermodynamic,park2023observation,xu2023observation}. Later first-principles studies incorporating lattice relaxation focused increasingly on the topology of higher minibands~\cite{jia2024moire,mao2024transfer,mao2025universal,zhang2024polarization,xu2025multiple}. Although their detailed phase boundaries remain model dependent, several calculations find multiple consecutive same-sign $C=1$ bands near $2^\circ$~\cite{mao2025universal,zhang2024polarization,xu2025multiple}, consistent with the cumulative QSH conductance observed at successive even-integer fillings~\cite{kang2024evidence}. At $1.89^\circ$, Refs.~\cite{xu2025multiple,mao2025universal} identified five isolated $K$-valley bands with $C=+1$. The five-band assignment was verified using Berry-curvature integration, Wilson-loop flow, edge-state spectra, and the associated quantized spin Hall conductivity. Because independent calculations at precisely $1.89^\circ$ remain limited, we regard it as a well-supported first-principles result rather than a field-wide consensus.

For tWSe$_2$, several independent calculations conclude that, within a given valley, the two topmost valence bands both carry Chern number $C=+1$ over an intermediate range of small twist angles~\cite{devakul2021magic,kundu2022moire,zhang2025transferable}. A subsequent lattice-relaxed first-principles study predicted that these two Chern numbers reverse sign at smaller twist angles, below approximately $1.5^\circ$~\cite{zhang2024polarization}. A recent scanning tunneling microscopy (STM) study supports this prediction by reporting a reversal of the layer-pseudospin texture near $1.42^\circ$~\cite{lv2025microscopic}.

\section{Strong correlations in flat Chern bands}
\label{sec:theory-topo-FCI}

This section summarizes theoretical principles that connect topological moir\'e bands and strong interactions to FCIs, emphasizing analytical approaches built on ``ideal bands'' and quantum geometry, and specifying their limitations in realistic materials and numerical studies.

When interactions dominate within an isolated moir\'e flat band, exchange can polarize internal degrees of freedom (spin/valley), converting a partially filled multiplet into a single spin-polarized Chern band~\cite{PhysRevLett.124.187601,PhysRevX.10.031034,PhysRevX.8.031089}. This yields Chern ferromagnetism and an IQAH insulator; when only partial polarization occurs, one obtains anomalous Hall metals~\cite{doi:10.1126/science.aaw3780,doi:10.1126/science.aay5533,tschirhart2021imaging}. At fractional filling, incompressible FCIs may appear provided the projected interactions favor Laughlin-like correlations and the single-particle quantum geometry is favorable~\cite{cai2023signatures,park2023observation,xu2023observation,zeng2023thermodynamic,kang2024evidence,lu2024fractional,xie2025tunable}.

In the flat-band limit, the kinetic energy is negligible and the projected many-body Hamiltonian reduces to~\cite{lee2019theory,PhysRevResearch.3.L032070,PhysRevResearch.6.L032063}
\begin{equation}\label{eq:Hmb}
    H = \tfrac{1}{2}\sum_{\mathbf{q}} V(\mathbf{q})\, \hat{\rho}_{\mathbf{q}} \hat{\rho}_{-\mathbf{q}},
\end{equation}
where the projected density operator
$\hat{\rho}_{\mathbf{q}}=\sum_{\mathbf{k}} \lambda_{\mathbf{q}}(\mathbf{k})\, c^\dagger_{\mathbf{k}} c_{\mathbf{k+q}}$
is fully determined by the form factors $\lambda_{\mathbf{q}}(\mathbf{k})=\langle u_{\mathbf{k}}|u_{\mathbf{k+q}}\rangle$. These form factors encode the single-particle quantum-geometric input that ultimately controls the interaction matrix elements in numerical calculations of the many-body Hamiltonian. A compact diagnostic of band geometry is the quantum geometric tensor~\cite{provost1980riemannian}
\begin{equation}
    \eta_{\mu\nu}(\mathbf{k}) = \langle \partial_\mu u_{\mathbf{k}} | [1-|u_{\mathbf{k}}\rangle\langle u_{\mathbf{k}}|] | \partial_\nu u_{\mathbf{k}} \rangle,
\end{equation}
whose imaginary part gives the Berry curvature $\Omega(\mathbf{k})$ and whose real part is the Fubini--Study metric $g_{\mu\nu}(\mathbf{k})$ (also known as the quantum metric). These satisfy the pointwise inequality $\mathrm{Tr}\,g(\mathbf{k}) \ge |\Omega(\mathbf{k})|$. ``Ideal'' lowest-Landau-level (LLL)-like bands are (i) energetically isolated and nearly flat, and (ii) quantum-geometrically near-ideal (trace/determinant bounds nearly saturated). With ideal band geometry and uniform Berry curvature~\cite{roy2014band}, the projected densities approximately obey the Girvin--MacDonald--Platzman (GMP) algebra~\cite{PhysRevB.33.2481}, and Haldane pseudopotential intuition~\cite{PhysRevLett.51.605,PhysRevB.31.5280,sarkar2026similar} transfers from Landau levels to the lattice, supporting robust Laughlin-type FCIs. Rigorous constructions (e.g., momentum-space holomorphic or ``vortexable'' bands) show when exact LLL-like many-body eigenstates and exact fractional ground states can exist on the lattice~\cite{PhysRevLett.127.246403,PhysRevResearch.5.023167,1zg9-qbd6,PhysRevResearch.2.023237,PhysRevLett.134.106502,PhysRevB.104.045103,PhysRevB.104.045104,PhysRevB.104.115160,PhysRevB.108.205144}. Related analysis is provided in Ref.~\cite{sarkar2026similar}. These tools explain why improved band geometry, close to the ideal-band limit and with a uniform quantum metric, typically enhances many-body gaps and stabilizes FCIs.

Important caveats apply. Real materials rarely saturate the trace bound: Bloch wavefunctions are nonideal, Berry curvature fluctuates, and finite-size numerics sample the actual form factors rather than their idealized continuum limit. Deliberate deviations from the ideal limit can in fact enhance many-body gaps for particular interactions or fillings~\cite{PhysRevLett.133.156504,PhysRevResearch.6.L032063,PhysRevB.105.045144,PhysRevLett.122.106405,PhysRevLett.128.176404,PhysRevLett.128.176403,fonseca2025gradient,wu2026modeling,yang2025fractional}, and multi-band or higher-Chern constructions realize phases not adiabatically connected to stacked Landau levels~\cite{PhysRevLett.132.246401,becker2022fine,sarkar2025unconventional}, including candidate non-Abelian orders that demand diagnostics beyond the trace bound. FCIs can also be realized in the absence of band topology owing to an inhomogeneous distribution of quantum geometry~\cite{lin2026fractional,liu2025topological,lu2025bosonic}. Engineering robust FCIs therefore requires jointly optimizing flatness (bandwidth/gap) and quantum-geometric metrics while validating predictions against form-factor-resolved numerics across non-ideal regimes~\cite{fonseca2025gradient,wu2026modeling}.

\section{Experimental progress in moir\'{e} TMDs}

\subsection{Correlated and topological phases in TMD heterobilayers}

TMD heterobilayer moir\'e superlattices have emerged as a highly tunable platform for studying strongly correlated electrons. Early experiments on angle-aligned WSe$_2$/WS$_2$ and similar systems revealed nearly flat moir\'e bands that host strong Coulomb interactions, leading to Mott insulating behavior at moir\'e filling factor $\nu = -1$ (one hole per moir\'e unit cell, corresponding to half filling of the first moir\'e valence miniband; throughout this review, negative values of the moir\'e filling factor $\nu$ denote hole doping) and generalized Wigner crystal phases at fractional moir\'e fillings (Fig.~3a)~\cite{regan2020mott,tang2020simulation}. The generalized Wigner crystal phases are correlation-driven incompressible charge-ordered states that are commensurate with the underlying moir\'e superlattice (Fig.~3b)~\cite{regan2020mott,xu2020correlated,chu2020nanoscale,jin2021stripe,li2021imaging,huang2021correlated,li2021charge,liu2021excitonic}. Such charge-ordered states typically preserve the rotational symmetry of the moir\'e superlattice, but can also break it, giving rise to stripe phases~\cite{jin2021stripe}. These phenomena can be understood based on a single-band extended Hubbard model on a triangular lattice.

As elaborated in Sec.~2, moir\'e TMD bands are not only flat but can also carry finite Berry curvature. Experimentally, the first system realizing such topologically nontrivial moir\'e flat bands in TMD-based materials was the R-type MoTe$_2$/WSe$_2$ heterobilayer~\cite{li2021quantum}. We would like to clarify that the stacking configuration was incorrectly assigned in earlier studies~\cite{li2021quantum,zhao2024realization,li2021continuous}.  These studies identified the stacking order of angle-aligned MoTe$_2$/WSe$_2$ bilayers using second-harmonic generation (SHG) measurements and consequently attributed the stacking configuration hosting topological phases to H-type stacking. Recent scanning transmission electron microscopy (STEM) studies~\cite{han2026stacking,wang2026destructive} directly determined the atomic stacking and showed that the SHG response in the MoTe$_2$/WSe$_2$ system is opposite to the conventional expectation for TMD bilayers: destructive SHG corresponds to R-type stacking instead of H-type stacking in angle-aligned MoTe$_2$/WSe$_2$. Therefore, the topologically nontrivial moir\'e band previously attributed to H-type stacking is now understood to be associated with R-type stacking. Owing to the relatively small valence-band offset between MoTe$_2$ and WSe$_2$, an applied perpendicular electric field can effectively tune the interlayer potential difference and thereby modify the degree of band hybridization. This allows electric-field control of band inversion and the associated band topology in R-type MoTe$_2$/WSe$_2$ heterobilayers, realizing a tunable Kane--Mele--Hubbard system. In particular, experiments revealed that the system undergoes a phase transition from a Mott insulating state to an IQAH insulator at moir\'e filling factor $\nu = -1$~\cite{li2021quantum}. When the first moir\'e valence band is fully filled, namely at $\nu = -2$, a closing and reopening of the band gap is observed, corresponding to a transition from a trivial band insulator to a QSH insulator (Fig.~3c--f)~\cite{li2021quantum,zhao2024realization}. Figure~3g summarizes the phase diagram of the R-type MoTe$_2$/WSe$_2$ heterobilayer based on the existing experimental results.

\subsection{Integer and fractional Chern insulators in twisted TMD homobilayers}

Twisted homobilayer TMDs provide a complementary platform in which both band topology and electron correlations can be tuned by the twist angle~\cite{wu2019topological,yu2020giant,PhysRevResearch.3.L032070,devakul2021magic}. Early experiments mainly focused on the strong-correlation phenomena in tWSe$_2$~\cite{wang2020correlated,ghiotto2021quantum,xu2022tunable}.
In 2023, magnetic circular dichroism measurements~\cite{anderson2023programming} uncovered robust ferromagnetism accompanied by spontaneous valley polarization in R-type tMoTe$_2$ with a twist angle of about $4^\circ$, within a moir\'e hole-filling range from $\nu \approx -1.25$ to $-0.5$. These results identified R-type tMoTe$_2$ as a promising platform for exploring FQAH states and other interaction-driven topological phases. Two subsequent optical studies~\cite{cai2023signatures,zeng2023thermodynamic} reported evidence for zero-field integer and fractional Chern insulator states in tMoTe$_2$. In particular, Cai et al.~\cite{cai2023signatures} tracked changes in photoluminescence intensity and spectral shifts as functions of filling factor $\nu$ and displacement field $D$, while Zeng et al.~\cite{zeng2023thermodynamic} employed an excitonic sensor layer to probe the electronic compressibility (Fig.~4c). Both experiments revealed incompressible states at $\nu = -1$ and $-2/3$, and Cai et al.~\cite{cai2023signatures} further resolved a state at $\nu = -3/5$. The Chern numbers $C$ extracted for these states are consistent with the corresponding filling factors, inferred from St\v{r}eda-relation slopes $\partial n / \partial B = C e / h$ under applied out-of-plane magnetic fields (Fig.~4a).

Shortly thereafter, two independent transport studies provided definitive evidence of both the IQAH and FQAH effects in tMoTe$_2$~\cite{park2023observation,xu2023observation}. A key challenge in these experiments was the achievement of reliable electrical contacts for tMoTe$_2$ at low temperatures. The two studies adopted different contact-engineering approaches, including Pt contacts combined with local electrostatic doping~\cite{park2023observation} and 2H-TaSe$_2$ contacts together with a Si/SiO$_2$ gate~\cite{xu2023observation} to induce heavy hole doping in the contact regions. Using these optimized device architectures, both groups observed anomalous Hall conductance plateaus at $\nu = -1$ and $-2/3$ in $3.7^\circ$--$3.9^\circ$ tMoTe$_2$, with values of \textit{e}$^2$/\textit{h} and 2\textit{e}$^2$/3\textit{h} (with a few-percent accuracy), respectively, accompanied by pronounced local minima in the longitudinal resistance. Park et al.~\cite{park2023observation} further provided transport evidence for the FQAH effect at $\nu=-3/5$. These results established the first direct observation of FQAH effects (Fig.~4b,d-f).

Although the FQAH effect was already evident in the initial experiments, the longitudinal resistance remained on the order of kilo-ohms, indicating residual dissipation. This behavior was primarily attributed to disorder effects arising from limitations in device quality~\cite{das2024zero}. Subsequent advances in single-crystal synthesis and device fabrication led to substantial improvements in sample quality. Transport studies on high-quality tMoTe$_2$ devices with similar twist angles ($\theta \simeq 3.7^\circ$--$3.9^\circ$) revealed more FQAH states ($\nu = -2/3$, $-3/5$, $-4/7$, and $-5/9$) with significantly improved quantization and reduced dissipation~\cite{park2026observation,xu2025signatures}. In particular, Park et al.~\cite{park2026observation} reported the FQAH effect at $\nu = -2/3$ with nearly vanishing longitudinal resistance. Xu et al.~\cite{xu2025signatures} revealed a variety of emergent phases within the first moir\'e flat band of $3.8^\circ$--$3.9^\circ$ tMoTe$_2$ beyond the FQAH effect (Fig.~5). These include reentrant integer quantum anomalous Hall (RIQAH) states and unconventional superconductivity that appears in close proximity to the $\nu = -2/3$ FQAH state. Remarkably, the superconducting phase develops from a spin--valley-polarized anomalous Hall metal and exhibits magnetic hysteresis and magnetic switching phenomena. These findings demonstrate a subtle interplay between fractional topological phases, magnetism, and superconductivity in tMoTe$_2$ moir\'e systems.

Recent studies have also shown that the nontrivial topology of tMoTe$_2$ extends beyond the first moir\'e flat band to higher minibands~\cite{kang2024evidence,xu2025interplay,park2025ferromagnetism,an2025observation,li2025universal,kang2025time}. Correlation-driven ferromagnetism has been observed in both the second~\cite{xu2025interplay,park2025ferromagnetism,an2025observation} and third moir\'e bands~\cite{li2025universal,kang2025time}, and the second moir\'e band hosts an integer Chern insulator at half filling ($\nu = -3$) under moderate magnetic fields~\cite{xu2025interplay,park2025ferromagnetism}, whose Chern number depends on the twist angle. Transport signatures consistent with QSH states have been reported at both fully filled topological minibands ($\nu = -2$, $-4$, $-6$) and at $\nu = -3$ in $2.1^\circ$ tMoTe$_2$~\cite{kang2024evidence}. Spontaneous time-reversal symmetry breaking at $\nu = -3$ has also been observed over a twist angle range from $2.1^\circ$ to $3.7^\circ$~\cite{li2025universal,kang2025time}. Theoretical studies~\cite{Reddy2024NonAbelianFI,xu2025multiple,wang2025higher,chen2025robust} further suggest that the second moir\'e band near $2^\circ$ possesses a quantum geometry analogous to that of the second Landau level, providing a promising platform for realizing non-Abelian fractional quantum anomalous Hall states at zero magnetic field. The stability of the FQAH effect within the first moir\'e miniband in tMoTe$_2$ has been investigated by introducing a remote layer~\cite{liu2025fractional} and adjusting the twist angle~\cite{sun2026twist,wu2026observation}. These experimental results suggest that the FQAH state competes with topological charge density wave (CDW) orders, and its ground-state stability is strongly influenced by the flat-band quantum geometry. More recently, experimental studies have extended tMoTe$_2$ to alternating twisted trilayers~\cite{beach2026electrically}, where displacement-field tuning enables a transition between correlated magnetic states and integer and fractional Chern insulating states through the reconstruction of the moir\'e lattice and band topology. On the theory side, the two coexisting moir\'e patterns in twisted TMD trilayers produce band structures beyond those of bilayers: kagome flat bands and quantum-well-like states from lattice relaxation~\cite{nakatsuji2025moire}, an isolated $C=-2$ topmost band tunable by displacement field~\cite{choi2025higher}, and FCIs in alternating twisted MoTe$_2$ multilayers~\cite{feng2026fractional}. Layer number and stacking further tune the relative energies of coexisting $\Gamma$- and $K$-valley flat bands~\cite{qi2026chern}, while lattice reconstruction remains confined to the two moir\'e interface layers~\cite{fan2025layerwise}.

In contrast, FQAH states have not yet been experimentally established in tWSe$_2$. Nevertheless, evidence of IQAH states has been reported in tWSe$_2$ at relatively small twist angles. In particular, local compressibility measurements revealed a series of Chern insulating states near a twist angle of $1.23^\circ$~\cite{foutty2024mapping}. More recently, optical measurements provided direct evidence of spontaneous ferromagnetism associated with a $C=1$ IQAH state at $\nu = -1$ in tWSe$_2$ near $2^\circ$~\cite{gao2026probing}. These observations establish an important commonality between the two materials: both can support interaction-driven topological states, although their experimentally observed phase diagrams differ substantially across the twist-angle ranges explored so far. At comparable twist angles, tWSe$_2$ generally exhibits wider moir\'e minibands than tMoTe$_2$, largely owing to its smaller effective carrier mass. This suggests that realizing FQAH states in tWSe$_2$ may require smaller twist angles, where narrower moir\'e bands can enhance electron correlations. Beyond the effective mass difference, however, a comprehensive and conclusive microscopic understanding of the distinct phase diagrams in these two systems is still lacking. Recent theoretical studies~\cite{zhang2024polarization,zhang2025transferable} have suggested that differences in lattice relaxation, moir\'e potentials, and the competition between ferroelectric and piezoelectric effects can significantly modify the band topology and quantum geometry. These effects can strongly influence the stability of fractional topological states and their competition with other correlated phases.

The rich correlated and topological phases in tMoTe$_2$ and tWSe$_2$ have also been investigated and manipulated using a variety of experimental probes and techniques. Optical measurements have revealed signatures of a zero-field composite Fermi liquid~\cite{goldman2023zero,dong2023composite,lu2024fractional_composite} at $\nu = -1/2$~\cite{anderson2024trion}, and an FQAH state at $\nu = -1/3$~\cite{pan2026optical}, along with a range of other correlated and fractional states in tMoTe$_2$~\cite{wang2025hidden,chang2026evidence,li2026signatures}. Complementary transport measurements will be valuable for further understanding these states and for providing more direct evidence of their topological nature. Optical excitation and bias currents have also been used to manipulate moir\'e Chern ferromagnetism~\cite{anderson2025magnetoelectric,huber2026optical,holtzmann2026optical,cai2026optical}. Recent pressure-tuning experiments on tWSe$_2$ have demonstrated that enhanced interlayer coupling stabilizes ferromagnetism and strengthens the IQAH state, while further increasing pressure drives a transition to a topologically trivial regime~\cite{jiao2026hydrostatic}. Beyond optical and transport studies, a variety of local probes have further elucidated the nature of moir\'e topological flat bands, providing complementary microscopic insights into their electronic structure and emergent many-body phenomena. Microwave impedance microscopy (MIM) on tMoTe$_2$~\cite{ji2024local} produces real-space conductivity maps that resolve insulating bulk and conducting edges in both the IQAH and FQAH phases, while scanning SQUID measurements~\cite{redekop2024direct} image magnetic domains, edge currents, and the thermodynamic gaps of FCI states.  STM and scanning tunneling spectroscopy (STS) on tMoTe$_2$ and tWSe$_2$ resolves the spatially varying layer polarization within the moir\'e unit cell, consistent with the layer-pseudospin skyrmion texture~\cite{liu2024imaging,thompson2025microscopic,zhang2025experimental}, and angle-resolved photoemission spectroscopy (ARPES) has begun to map the moir\'e band structure in tMoTe$_2$ directly~\cite{deng2025nonmonotonic,chen2026visualizing,chen2025moir}.

\subsection{Superconductivity in twisted TMD homobilayers}

Beyond the study of fractional topological states, significant progress has recently been made in the experimental investigation of superconductivity in TMD moir\'e flat-band systems. Recent transport experiments have observed superconductivity in twisted homobilayer TMDs. At twist angles of $3.5^\circ$ and $3.65^\circ$, Xia et al.~\cite{xia2025superconductivity} reported a superconducting state in tWSe$_2$ at $\nu = -1$ at vanishing displacement field ($D \approx 0$) (Fig.~6a). At a larger twist angle of $5.0^\circ$, Guo et al.~\cite{guo2025superconductivity} observed superconductivity around $\nu = -1$ at finite displacement field, with a maximum critical temperature of $T_c \approx 426~\mathrm{mK}$. This superconducting phase is adjacent to a metallic regime with Fermi-surface reconstruction likely linked to antiferromagnetic (AFM) correlations, and a sharp low-temperature boundary separates the superconducting and AFM phases (Fig.~6b,c). Subsequent experiments~\cite{xia2026bandwidth,guo2026angle} found that the superconducting state evolves smoothly with twist angle $\theta \approx 3.5^\circ$--$5^\circ$ and at all twist angles is proximal to a Fermi-surface reconstruction (Fig.~6d). These findings suggest that superconductivity in tWSe$_2$ may be mediated by spin fluctuations, akin to the unconventional pairing mechanism in heavy-fermion and cuprate superconductors. More recently, superconductivity has also been reported in twisted trilayer WSe$_2$ near $\nu = -1$ and $-1/2$~\cite{jeong2026superconductivity}, and a new superconducting dome has also been observed near $\nu = -1/2$ in twisted bilayer WSe$_2$, accompanied by an extended strange-metal regime~\cite{xia2026extended}. Notably, all these superconducting states in tWSe$_2$ have been observed in valley-degenerate regimes, without evidence of ferromagnetism arising from spontaneous valley polarization. In twisted monolayer/bilayer WSe$_2$, the displacement field can switch the low-energy moir\'e physics between the $K$ and $\Gamma$ valleys, giving rise to contrasting correlated insulating states at $\nu=-1$ and generalized Wigner crystals at $\nu=-1/3$~\cite{kuklin2026contrasting}.

As discussed in the previous section, tMoTe$_2$ can host both IQAH/FQAH states and superconductivity within the first moir\'e valence band. In high-quality samples at $\theta \approx 3.83^\circ$--$3.93^\circ$~\cite{xu2025signatures}, transport measurements revealed an IQAH state at $\nu = -1$, multiple FQAH states at $\nu = -2/3$, $-3/5$, and $-4/7$, and an RIQAH state near $\nu \approx -0.63$ at $D = 0$ (Fig.~5). Another RIQAH state was observed near $\nu \approx -0.7$ at finite $D$. Superconductivity emerges within a narrow filling range of $\nu \approx -0.71$ to $-0.76$ near $D = 0$, from a normal state exhibiting an anomalous Hall response and magnetic hysteresis, demonstrating at least partial valley polarization and, due to spin--valley locking in TMDs, concomitant spin polarization.

More recently, transport studies on tMoTe$_2$ with larger twist angles ($\theta > 5.6^\circ$)~\cite{sun2026twist} revealed superconductivity adjacent to the correlated insulating phase at $\nu = -1$, with phase diagrams closely resembling those previously reported in tWSe$_2$~\cite{xia2026bandwidth,guo2026angle} (Fig.~6e). Despite these similarities at large twist angles, the two materials exhibit qualitatively different phase evolution as $\theta$ decreases. At $\nu = -1$, the topologically trivial correlated insulating state in tMoTe$_2$ is progressively suppressed and replaced by an IQAH state, whereas the corresponding trivial insulating phase in tWSe$_2$ becomes more robust and extends over a broader displacement-field range at smaller twist angles (Fig.~6). This contrast highlights the distinct interplay between band topology and electron correlations in the two systems.

Together, these observations suggest the existence of at least two distinct superconducting regimes in twisted TMD homobilayers. At smaller twist angles, superconductivity in tMoTe$_2$ emerges from a valley-polarized normal state in close proximity to fractional topological phases. By contrast, at larger twist angles, superconductivity in both tMoTe$_2$ and tWSe$_2$ develops in a valley-degenerate regime without evidence of spontaneous valley polarization.

The microscopic pairing mechanism in moir\'e flat-band superconductors remains under active investigation. A Kohn--Luttinger/random-phase-approximation (RPA) analysis on a realistic continuum model of tMoTe$_2$~\cite{xu2025chiral} shows that intravalley repulsion in a spin-polarized Chern band can stabilize a chiral $p+ip$ pairing channel at $D \approx 0$, with time-reversal breaking inherited from the valley-polarized normal state (Fig.~6f).
Related studies of tMoTe$_2$ further predict a finite-momentum superconducting state arising from the same chiral bands~\cite{chen2026finite,hu2025layer}.
A second class of proposals invokes spin-fluctuation-mediated pairing near a magnetic instability: weak-coupling RPA, functional renormalization group, and continuum-model analyses of tWSe$_2$~\cite{schrade2024nematic,klebl2023competition,christos2025approximate,qin2025topological,chubukov2025quantum,zhu2025superconductivity,xie2025superconductivity,tuo2025theory,guerci2024topological,fischer2025theory,jin2026gossamer} converge on intervalley antiferromagnetic or spin--valley fluctuations as the dominant pairing glue, yielding nematic, chiral, or topological order parameters in competition with adjacent density-wave phases. First-principles calculations further show that the electron--phonon coupling in tWSe$_2$ is enhanced at large twist angles ($\theta \geq 5^\circ$), even though the density of states there is much smaller than at small angles~\cite{mao2026interference}. A more distinctive scenario, motivated by the FCI--superconductivity adjacency observed in $\theta \approx 3.83^\circ$--$3.93^\circ$ tMoTe$_2$, is anyon superconductivity, in which condensation of composite bosons obtained by doping a fractional Chern insulator drives pairing~\cite{shi2025doping,divic2025anyon,pichler2026microscopic,nosov2026anyon,zhang2025holon,shi2025anyon,fan2026hidden}; this picture also connects naturally to the RIQAH plateaus observed at intermediate fractions. 
In a closely related proposal, doping a flat band away from its fractionalized parent state can drive a direct transition from an anyonic state to chiral topological superconductivity, providing an explicit route by which an FQAH parent state spawns chiral pairing~\cite{guerci2025fractionalization,wang2025chiral}. Although most theoretical studies start from material-specific continuum models parameterized by DFT calculations rather than idealized models, model-dependent assumptions and the similar phenomenology predicted by competing mechanisms make it difficult to determine which is responsible for the observed superconductivity.
Distinguishing these scenarios requires direct measurements of the order-parameter symmetry, its spin and valley content, and the field- and disorder-dependence of $T_c$; current data are not yet sufficient. Whether the moir\'e superconductor inherits topological character from its FQAH parent state---and how the chiral superconducting, FQAH, and RIQAH phases connect across a single phase diagram---is an exciting open question that ties together the topological and superconducting facets of moir\'e flat bands.

\section{Open challenges and future directions}

\subsection{Exploring non-Abelian FQAH states}

Building on the theoretical and experimental realization of FQAH states in tMoTe$_2$ at relatively large twist angles around $3^\circ$--$4^\circ$, attention has naturally shifted toward smaller angles and higher filling factors. At $\theta \sim 2.1^\circ$, experiments~\cite{kang2024evidence} have reported multiple QSH states at fillings $\nu=-2,-4,-6$, together with signatures of a fractional QSH (FQSH) state at $\nu=-3$. In parallel, large-scale DFT calculations on tMoTe$_2$ at small twist angles~\cite{zhang2024polarization,xu2025multiple} have identified multiple isolated $C=1$ Chern bands, and detailed comparisons between the moir\'e bands and Landau levels~\cite{wang2025higher,Li2024,Ahn2024} indicate a closely matched quantum geometry. Motivated by the established non-Abelian fractional quantum Hall states in Landau levels~\cite{Willett1987,moore1991nonabelions} and by the $\nu=-3$ signatures of an FQSH state in $2.1^\circ$ tMoTe$_2$, several theoretical works~\cite{chen2025robust,Reddy2024NonAbelianFI,abouelkomsan2025nonabelian,zhang2024nonabelian} have shown that continuum models of small-angle tMoTe$_2$ and related skyrmion-based models can host Moore--Read-type non-Abelian states. These developments have also reinvigorated the long-standing search for a fractional topological insulator (FTI), which has now been brought to bear on the moir\'e platform. However, the observed $\nu=-3$ state does not straightforwardly fit the simplest expectation of an FQSH phase built from a half-filled pair of opposite-$C$ Chern bands, and multiple competing states have been proposed. Subsequent measurements~\cite{li2025universal,kang2025time} have revealed spontaneous ferromagnetism at $\nu=-3$ in $2.1^\circ$ tMoTe$_2$, suggesting that the microscopic nature of the proposed FQSH state, particularly its interplay with time-reversal symmetry breaking, requires further investigation. On the other hand, recent pump-probe circular dichroism measurements~\cite{wang2026candidate} on $\theta \sim 3.7^\circ$--$3.9^\circ$ tMoTe$_2$ suggest that the correlated state at \(\nu=-4/3\) may be a candidate FTI. Establishing robust FQSH and non-Abelian FQAH states in moir\'e systems remains a central open problem.

On the experimental side, the fabrication of high-quality moir\'e semiconductor devices with small twist angles remains a challenge. During device assembly, strain, wrinkles, and trapped bubbles are frequently introduced, breaking the spatial uniformity of the superlattice and generating fluctuations in potential depth, interlayer spacing, and band alignment~\cite{rosenberger2020twist,enaldiev2020stacking,weston2020atomic,andrei2020graphene}. Such moir\'e disorder effects become increasingly pronounced at small twist angles. Moreover, at small twist angles, transport measurements face additional challenges associated with electrical contacts. Because smaller twist angles correspond to lower moir\'e carrier densities, achieving low-resistance ohmic contacts at the relevant filling factors becomes more difficult. New device architectures and contact-engineering strategies may be required to explore non-Abelian FQAH states in small-twist-angle MoTe$_2$ devices.

Theoretically, large-scale and accurate many-body quantum simulations become particularly essential. A commonly adopted approach is to extract the parameters of a continuum moir\'e Hamiltonian from first-principles calculations and then include Coulomb interactions for exact diagonalization (ED) studies. Although this framework has achieved reasonable accuracy, its precision is ultimately limited by the approximations of the continuum model, which can only describe the bands very close to the Fermi level reliably. A more accurate route would be to perform ED calculations directly based on the \textit{ab initio} wave functions obtained from DFT, thereby avoiding the loss of information in the model reduction process. 
However, the construction of the many-body Hamiltonian requires diagonalizing extremely large matrices, which restricts the accessible filling range. To overcome these limitations, it is crucial to develop scalable quantum many-body approaches capable of treating large Hilbert spaces efficiently. Emerging techniques such as neural quantum states offer a promising pathway toward simulating low-filling correlated phenomena in moir\'e materials~\cite{luo2024simulating,luo2025solving}. Large-scale computational simulations assisted by machine learning can also capture relaxation-induced reconstruction and strain textures, providing valuable theoretical guidance for device design, material optimization, and structural interpretation.

\subsection{Engineering Majorana and parafermionic zero modes based on semiconductor moir\'e systems}

Topological quantum computation requires the realization and manipulation of non-Abelian anyons, whose braiding operations implement fault-tolerant unitary gates protected against local perturbations. Beyond the direct realization of non-Abelian FQAH states, semiconductor moir\'e systems offer at least two additional routes toward topological quantum computation. 

The first route builds on parafermionic zero modes predicted to arise at the interface between an FQAH or FQSH edge and a conventional $s$-wave superconductor~\cite{cheng2012superconducting,clarke2013exotic,lindner2012fractionalizing,vaezi2014superconducting}. These parafermionic bound states generalize Majorana zero modes and possess a richer non-Abelian structure, potentially enabling a broader set of topologically protected operations. The ability to engineer and electrostatically tune fractional topological phases in moir\'e semiconductor systems provides a natural platform for realizing such hybrid devices. The second route exploits the intrinsic chiral superconductivity proposed and experimentally motivated in tMoTe$_2$, where superconductivity emerges from a spin--valley-polarized normal state~\cite{xu2025signatures,xu2025chiral}. In this scenario, the superconducting state may realize a topological ($p+ip$) state supporting Majorana zero modes bound to individual vortices. The resulting vortex manifold forms a topologically protected qubit space whose braiding statistics can be harnessed for quantum information processing. Further experiments are required to clarify the nature of this superconductivity and its relationship to nearby FQAH phases. Nevertheless, a particularly attractive feature of tMoTe$_2$ is that both FQAH phases and superconductivity can be hosted within the same device architecture, with transitions between them controlled solely by electrostatic gating. Such tunability not only offers a unique opportunity to study the interplay between fractional topological order and unconventional superconductivity in a single material platform, but also offers a nearly ideal platform for engineering Majorana and parafermion zero modes in gate-defined hybrid devices.

Despite these promising proposals, parafermion zero modes have not yet been unambiguously identified in electronic materials. Hybrid devices coupling conventional fractional quantum Hall edge states to superconductors have exhibited possible crossed Andreev reflection, an important prerequisite for parafermion formation but not direct evidence of the zero modes themselves~\cite{gul2022andreev}. More broadly, interferometric, collision, and time-domain measurements have provided compelling evidence for Abelian anyonic statistics in conventional fractional quantum Hall systems~\cite{bartolomei2020fractional,nakamura2020direct,kundu2023anyonic,ruelle2025time}, whereas the controlled braiding of non-Abelian anyons remains an outstanding experimental goal.

Against this background, a definitive demonstration of non-Abelian statistics will likely require probes that go beyond conventional transport measurements. Shot-noise spectroscopy capable of resolving fractional quasiparticle charge and interferometric measurements sensitive to anyonic exchange phases remain the gold-standard diagnostics. For Majorana and parafermion zero modes, however, additional evidence will be required. Local spectroscopic signatures, such as robust zero-bias conductance peaks, can provide initial indications of zero-mode formation but are generally insufficient to establish their non-Abelian nature. More compelling evidence would come from the observation of the predicted ground-state degeneracies and their nonlocal correlations, for example through Coulomb-blockade spectroscopy, fusion-rule measurements, or parity-sensitive interferometry. The high degree of electrostatic tunability available in semiconductor moir\'e devices may eventually enable such experiments.

\section{Conclusion and outlook}

The fractional quantum anomalous Hall effect has gone from a 2011 lattice-Chern-band proposal to an experimentally accessible phenomenon, with tMoTe$_2$ as the central moir\'e TMD platform; rhombohedral multilayer graphene aligned with hBN provides a parallel platform in a different host. Across the moir\'e TMD family, gate-tuned devices now exhibit generalized Wigner crystals, Mott insulators, integer and fractional Chern insulators, QSH states, RIQAH phases, and unconventional superconductivity emerging from a moir\'e Chern band. These phases populate the phase diagrams of the Hubbard and Kane--Mele models and their multi-orbital, multi-valley extensions, with band topology, the interaction-to-bandwidth ratio, and the effective spin--orbit coupling controlled by twist angle, displacement field, and dielectric environment.

Methodological advances have kept pace with experiment. Machine-learning force fields have reduced lattice relaxation from $O(N^3)$ to $O(N)$, bringing twist angles below $1^\circ$ within reach of \textit{ab initio} study; GPU-accelerated transport and exact-diagonalization frameworks now treat the resulting flat-band Hamiltonians at experimentally relevant fillings; and quantum-geometry-resolved diagnostics provide quantitative criteria for FCI stability that extend the original ideal-band picture~\cite{PhysRevLett.133.156504,PhysRevResearch.6.L032063,PhysRevB.105.045144,yang2025fractional,liu2025parafermions}. Theory and experiment can now be confronted within a common, materials-grounded phase diagram for the FQAH problem.

Despite this remarkable progress, several important challenges remain. Experimentally, the realization of smaller-twist-angle devices with reduced disorder and improved electrical contacts will be essential for accessing the predicted non-Abelian FQAH phases. Theoretically, accurately treating realistic multi-band moir\'e Hamiltonians continues to require new many-body approaches capable of bridging first-principles electronic structure and strongly correlated quantum dynamics. Equally important is the need for experimental probes that go beyond conventional transport and optical measurements and directly characterize fractionalized excitations, topological degeneracies, and anyonic statistics.

Perhaps the most exciting prospect is that moir\'e semiconductors now bring together ingredients that raise the possibility of engineering Majorana and parafermionic zero modes within a single electrostatically defined device. Looking forward, a central goal will be to move beyond the identification of topological phases and toward the direct detection and manipulation of their emergent quasiparticles. Demonstrating fractional charge, nonlocal ground-state degeneracies, fusion rules, or braiding statistics would constitute a decisive step toward establishing the non-Abelian character of these states. Whether through intrinsic non-Abelian FQAH phases, parafermions at FQAH--superconductor interfaces, or Majorana modes in chiral superconductors, moir\'e semiconductor systems are rapidly evolving from a platform for discovering correlated topological phases into a platform for engineering and controlling topological quantum matter itself.

\newpage

\begin{figure}[H]
\centering
\includegraphics[width=\textwidth]{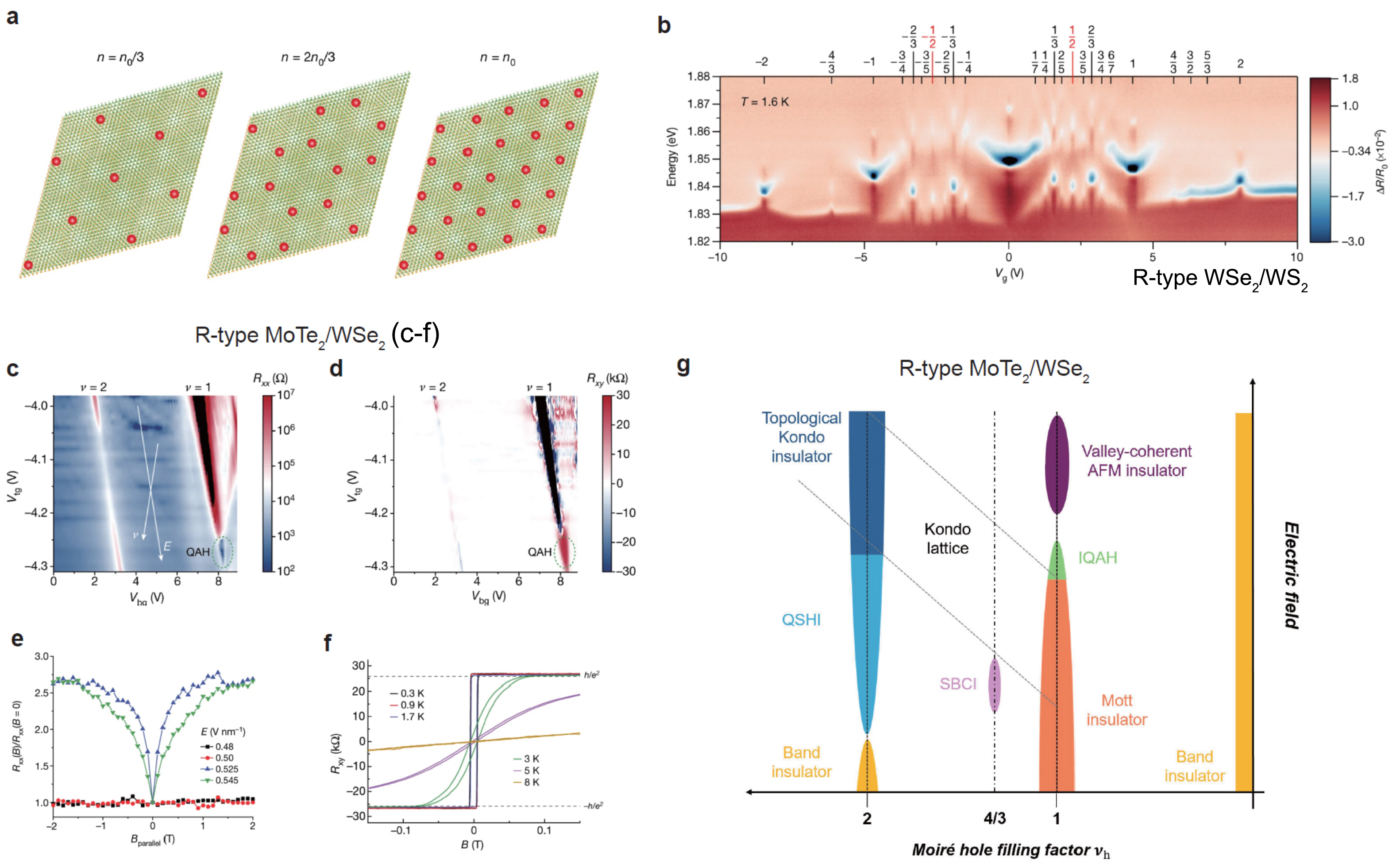}
\caption{
\textbf{Correlated and topological phases in 2D semiconductor moir\'e heterobilayers.}
(\textbf{a}) Schematic illustration of generalized Wigner crystal and Mott insulating states in TMD moir\'e superlattices.
(\textbf{b}) Mott insulating states and generalized Wigner crystals within the first moir\'e valence miniband and moir\'e conduction miniband of R-type WSe$_2$/WS$_2$, revealed by 2s exciton sensing measurements.
(\textbf{c},\textbf{d}) Longitudinal resistance $R_{xx}$ (\textbf{c}) and Hall resistance $R_{xy}$ (\textbf{d}) as functions of the top gate and bottom gate voltages in R-type MoTe$_2$/WSe$_2$. The integer QAH region is highlighted by the green dashed circle.
(\textbf{e}) In-plane magnetoresistance of R-type MoTe$_2$/WSe$_2$ at $\nu = -2$ and selected electric fields. Only the quantum spin Hall (QSH) phase exhibits strong in-plane magnetoresistance.
(\textbf{f}) Magnetic-field dependence of $R_{xy}$ of the QAH insulator at varying temperatures.
(\textbf{g}) Schematic phase diagram of R-type MoTe$_2$/WSe$_2$ moir\'e bilayers as a function of the moir\'e hole filling factor $\nu_\mathrm{h}$ and the perpendicular electric field $E$, including the quantum spin Hall insulator (QSHI), integer QAH (IQAH), symmetry-broken Chern insulator (SBCI) and antiferromagnetic (AFM) phases reported in experiments.
Panels (\textbf{c},\textbf{d}) and (\textbf{g}) keep the sign convention of the original publications, in which hole filling is positive. Thus $\nu = 1$ and $2$ in (\textbf{c},\textbf{d}) and $\nu_\mathrm{h}$ in (\textbf{g}) correspond to $\nu = -1$, $-2$ and $\nu = -\nu_\mathrm{h}$ in the main text.
Panel (\textbf{a}) is adapted from Fig.~2e of Ref.~\cite{regan2020mott} and panel (\textbf{b}) from Fig.~2a of Ref.~\cite{xu2020correlated}. Panels (\textbf{c})--(\textbf{f}) are adapted from Figs.~1c, 1d, 4d, and 2a of Ref.~\cite{li2021quantum}. Panel (\textbf{g}) is adapted from Supplementary Figure~7 in the Supplemental Material of Ref.~\cite{tian2026emergence}.
}
\label{Ex1}
\end{figure}

\begin{figure}[H]
\centering
\includegraphics[width=\textwidth]{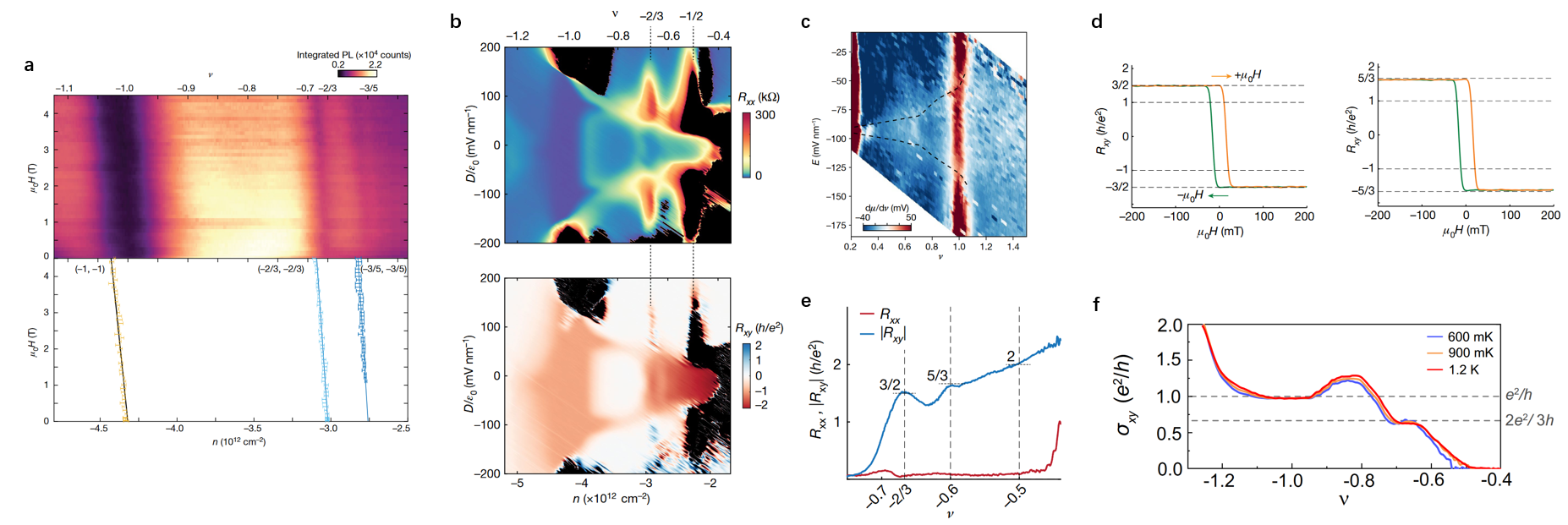}
\caption{
\textbf{Integer and fractional quantum anomalous Hall effects in twisted bilayer MoTe$_2$.}
(\textbf{a}) Spectrally integrated photoluminescence intensity versus moir\'e filling factor and perpendicular magnetic field in a $\sim 3.7^\circ$ tMoTe$_2$ device. The extracted Chern numbers of the $\nu = -1$, $-2/3$, and $-3/5$ states are consistent with the expected St\v{r}eda formula dispersion for integer and fractional Chern insulating states.
(\textbf{b}) Longitudinal resistance $R_{xx}$ (upper panel) and Hall resistance $R_{xy}$ (lower panel) as functions of $\nu$ and \textit{D} of tMoTe$_2$. The integer QAH (IQAH) effect was observed at $\nu=-1$, and fractional QAH (FQAH) effects were observed at $\nu = -2/3$ and $-3/5$.   
(\textbf{c}) Electronic incompressibility $d\mu/d\nu$ as a function of $\nu$ and electric field \textit{E} in tMoTe$_2$.
(\textbf{d}) Hall resistance $R_{xy}$ versus magnetic field at $\nu = -2/3$ and $-3/5$, exhibiting clear magnetic hysteresis loops.
(\textbf{e},\textbf{f}) $R_{xx}$ and $|R_{xy}|$ (\textbf{e}) and anomalous Hall conductance $\sigma_{xy}$ (\textbf{f}) versus moir\'e filling factor, showing quantized plateaus at both integer $\nu=-1$ and fractional $\nu=-2/3$.
Panel (\textbf{c}) keeps the sign convention of the original publication, in which hole filling is positive. Thus $\nu$ in (\textbf{c}) corresponds to $-\nu$ in the main text.
Panel (\textbf{a}) is adapted from Figs.~3b and 3c of Ref.~\cite{cai2023signatures}, panels (\textbf{b}), (\textbf{d}), and (\textbf{e}) from Figs.~1b,c, 3a,b, and 4c of Ref.~\cite{park2023observation}, and panel (\textbf{c}) from Fig.~3a of Ref.~\cite{zeng2023thermodynamic}. Panel (\textbf{f}) is adapted from Fig.~2e of Ref.~\cite{xu2023observation}.
}
\label{Ex2}
\end{figure}

\begin{figure}[H]
\centering
\includegraphics[width=0.8\textwidth]{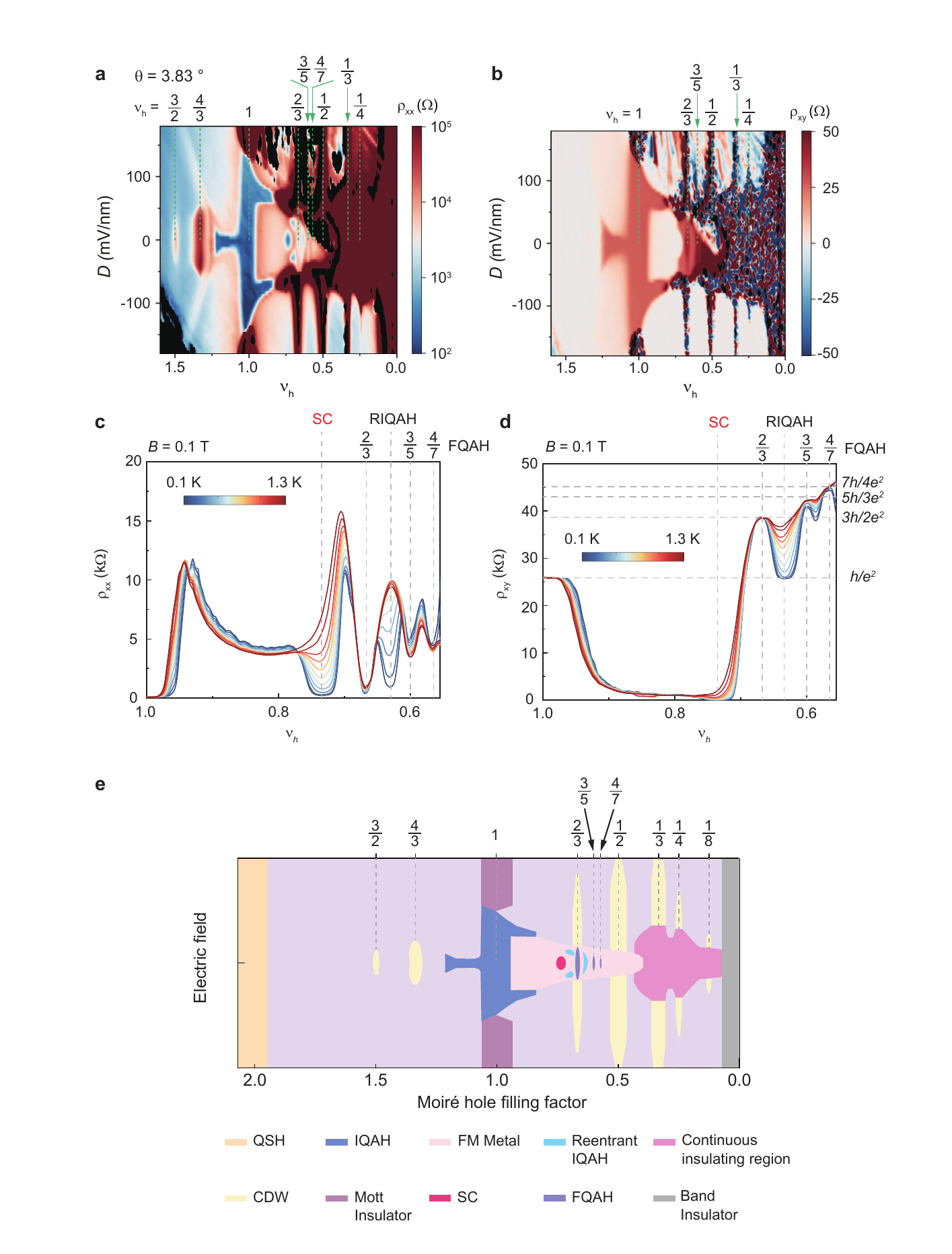}
\caption{
\textbf{Emergent quantum phases in high-quality tMoTe$_2$ within the first moir\'e valence miniband.}
(\textbf{a},\textbf{b}) Symmetrized longitudinal resistivity (\textbf{a}) and anti-symmetrized Hall resistivity (\textbf{b}) measured at \textit{B} = 0.1 T and \textit{T} = 100 mK in a high-quality $3.83^\circ$ tMoTe$_2$ device, as a function of \textit{D} and $\nu$.
(\textbf{c},\textbf{d}) Temperature dependence of symmetrized longitudinal resistivity (\textbf{c}) and anti-symmetrized Hall resistivity (\textbf{d}) versus $\nu$ at \textit{B} = 0.1 T and \textit{D} = 0. The $\nu = -2/3$, $-3/5$, and $-4/7$ FQAH states, reentrant IQAH (RIQAH) state, and the superconducting state are marked by vertical dashed lines.
(\textbf{e}) Schematic phase diagram of $3.83^\circ$ tMoTe$_2$ based on experimental data, including the quantum spin Hall (QSH), ferromagnetic (FM) metal, charge density wave (CDW) and superconducting (SC) phases.
All panels keep the sign convention of the original publication, in which hole filling is positive. Thus $\nu_\mathrm{h}$ corresponds to $\nu = -\nu_\mathrm{h}$ in the main text.
Panels (\textbf{a})--(\textbf{d}) are adapted from Figs.~1E, 1F, 3A, and 3B of Ref.~\cite{xu2025signatures}. Panel (\textbf{e}) was created by the authors.
}
\label{sc}
\end{figure}

\begin{figure}[H]
\centering
\includegraphics[width=\textwidth]{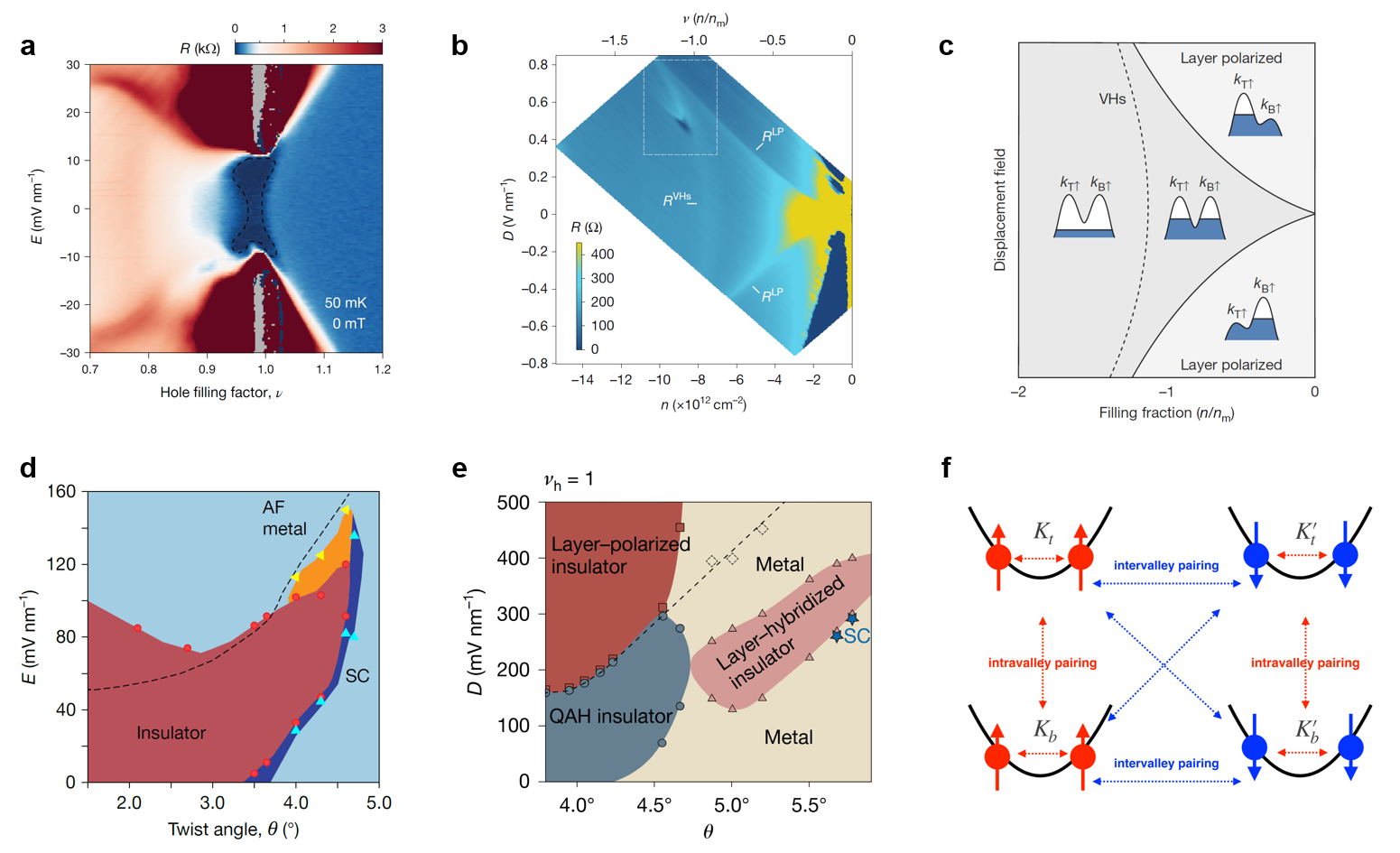}
\caption{
\textbf{Superconducting phase diagrams in twisted bilayer TMDs.}
(\textbf{a}) Longitudinal resistance $R_{xx}$ of a $3.5^\circ$ twisted bilayer WSe$_2$ versus electric field $E$ and filling factor $\nu$ near $\nu = -1$.
(\textbf{b}) Longitudinal resistance $R_{xx}$ of a $5^\circ$ twisted bilayer WSe$_2$ at zero magnetic field versus carrier density \textit{n} and displacement field \textit{D}. Negative carrier densities denote hole doping. The labeled features coincide with the boundaries in (\textbf{c}).
(\textbf{c}) A schematic phase diagram of the band structure and Fermi energy for a single isospin branch versus the displacement field and filling fraction. The effective low-energy band structure for one of the spin channels is shown in each region, and the dashed line marks the van Hove singularity (VHs).
(\textbf{d}) $\theta$--$E$ phase diagram of twisted bilayer WSe$_2$ at $\nu = -1$. The red region denotes the insulating phase, the narrow dark-blue region the superconducting (SC) phase, and the light-blue region the metallic phase, and AF denotes antiferromagnetic.
(\textbf{e}) $\theta$--$D$ phase diagram of twisted bilayer MoTe$_2$ at $\nu = -1$.
(\textbf{f}) Schematic of intervalley and intravalley pairing in a twisted TMD homobilayer. $K_t$ ($K_t'$) and $K_b$ ($K_b'$) denote the valleys of the top and bottom layers.
Panels (\textbf{a}) and (\textbf{e}) keep the sign convention of the original publications, in which hole filling is positive. Thus $\nu$ in (\textbf{a}) and $\nu_\mathrm{h}$ in (\textbf{e}) correspond to $-\nu$ and $\nu = -\nu_\mathrm{h}$ in the main text.
Panel (\textbf{a}) is adapted from Fig.~2a of Ref.~\cite{xia2025superconductivity} and panels (\textbf{b}) and (\textbf{c}) from Figs.~1g and 1f of Ref.~\cite{guo2025superconductivity}. Panel (\textbf{d}) is adapted from Fig.~1e of Ref.~\cite{xia2026bandwidth}, panel (\textbf{e}) from Fig.~3i of Ref.~\cite{sun2026twist}, and panel (\textbf{f}) from Fig.~1a of Ref.~\cite{xu2025chiral}.
}
\label{sc2}
\end{figure}

\newpage

\color{black}

\def\refnamex{References}
\renewcommand\bibfont{\normalsize}
%\bibliographystyle{sn-nature}
%\bibliography{Reference}

\vspace{+5 mm}
\noindent\textbf{Acknowledgments:} \\
N.M. acknowledges financial support from the Alexander von Humboldt Foundation. Y.Z. was supported by the Max Planck partner lab for quantum materials. N.M. and C.X. acknowledge financial support from the Deutsche Forschungsgemeinschaft (DFG, German Research Foundation) through the Würzburg--Dresden Cluster of Excellence ctd.qmat -- Complexity, Topology and Dynamics in Quantum Matter (EXC 2147, project-id 390858490). T.L. acknowledges support from the New Cornerstone Science Foundation through the XPLORER PRIZE. X.L. acknowledges the ``Shuguang Program'' supported by the Shanghai Education Development Foundation. F.X. is supported by the T.D. Lee scholarship.

\noindent\textbf{Author contributions:} All authors wrote the manuscript together.\\

\noindent\textbf{Competing interests:} The authors declare that they have no competing interests.

\newpage

\clearpage
\end{document}